\documentclass[sigplan,10pt,nonacm]{acmart}
\AtBeginDocument{%
  }

\usepackage{booktabs}
\usepackage{graphicx}
\usepackage{multirow}
\usepackage{tabularx}
\usepackage[T1]{fontenc}
\usepackage{enumitem}
\usepackage[table]{xcolor}

\renewcommand\footnotetextcopyrightpermission[1]{}
\hypersetup{keeppdfinfo}

\begin{document}

\title{KTransformers-FineTune: Beyond Offload with Layout-Aware and Schedule-Optimized Heterogeneous MoE Fine-Tuning}

\author{Peilin Li}
\affiliation{\institution{Tsinghua University}\city{Beijing}\country{China}}
\affiliation{\institution{Approaching.AI}\city{Beijing}\country{China}}
\email{pl-li26@mails.tsinghua.edu.cn}

\author{Xingxing Hao}
\affiliation{\institution{Approaching.AI}\city{Beijing}\country{China}}
\affiliation{\institution{Zhejiang University}\city{Hangzhou}\country{China}}
\email{mr.haoxx@zju.edu.cn}

\author{Hongbo Kang}
\affiliation{\institution{Tsinghua University}\city{Beijing}\country{China}}
\email{kanghongbothu@gmail.com}

\author{Hongtao Chen}
\affiliation{\institution{Tsinghua University}\city{Beijing}\country{China}}
\affiliation{\institution{Approaching.AI}\city{Beijing}\country{China}}
\email{cht22@mails.tsinghua.edu.cn}

\author{Weiyu Xie}
\affiliation{\institution{Approaching.AI}\city{Beijing}\country{China}}
\email{xwy21@mails.tsinghua.edu.cn}

\author{Yujie Yang}
\affiliation{\institution{Approaching.AI}\city{Beijing}\country{China}}
\affiliation{\institution{Harbin Institute of Technology, Shenzhen}\city{Shenzhen}\country{China}}
\email{yyj6666667@gmail.com}

\author{Bowen Wu}
\affiliation{\institution{Northwestern Polytechnical University}\city{Xi'an}\country{China}}
\affiliation{\institution{Approaching.AI}\city{Beijing}\country{China}}
\email{wubowen@mail.nwpu.edu.cn}

\author{Yaowei Zheng}
\affiliation{\institution{Beihang University}\city{Beijing}\country{China}}
\email{hiyouga@buaa.edu.cn}

\author{Huanming Shen}
\affiliation{\institution{Tsinghua University}\city{Beijing}\country{China}}
\affiliation{\institution{Approaching.AI}\city{Beijing}\country{China}}
\email{huanmingshen@outlook.com}

\author{Qingliang Ou}
\affiliation{\institution{Tsinghua University}\city{Beijing}\country{China}}
\affiliation{\institution{Approaching.AI}\city{Beijing}\country{China}}
\email{qql25@mails.tsinghua.edu.cn}

\author{Boxin Zhang}
\affiliation{\institution{Tsinghua University}\city{Beijing}\country{China}}
\affiliation{\institution{Approaching.AI}\city{Beijing}\country{China}}
\email{zhangbx24@mails.tsinghua.edu.cn}

\author{Jingqi Tang}
\affiliation{\institution{Tsinghua University}\city{Beijing}\country{China}}
\affiliation{\institution{Approaching.AI}\city{Beijing}\country{China}}
\email{tangjq25@mails.tsinghua.edu.cn}

\author{Ziwei Yuan}
\affiliation{\institution{Tsinghua University}\city{Beijing}\country{China}}
\affiliation{\institution{Approaching.AI}\city{Beijing}\country{China}}
\email{yzwliam@126.com}

\author{Jianwei Dong}
\affiliation{\institution{Tsinghua University}\city{Beijing}\country{China}}
\affiliation{\institution{Approaching.AI}\city{Beijing}\country{China}}
\email{dongjw24@mails.tsinghua.edu.cn}

\author{Jiaheng Dai}
\affiliation{\institution{Approaching.AI}\city{Beijing}\country{China}}
\email{jd4136@columbia.edu}

\author{Dongdong Kuang}
\affiliation{\institution{Beihang University}\city{Beijing}\country{China}}
\email{kingsleydodonow@gmail.com}

\author{Zhangchi Feng}
\affiliation{\institution{Beihang University}\city{Beijing}\country{China}}
\email{zcmuller@buaa.edu.cn}

\author{Qianrui Yang}
\affiliation{\institution{Tsinghua University}\city{Beijing}\country{China}}
\email{yangqr23@mails.tsinghua.edu.cn}

\author{Shaoyuan Chen}
\affiliation{\institution{DeepSeek-AI}\city{Hangzhou}\country{China}}
\email{chensy@deepseek.com}

\author{Jiahao Wang}
\affiliation{\institution{Approaching.AI}\city{Beijing}\country{China}}
\affiliation{\institution{Hangzhou Dianzi University}\city{Hangzhou}\country{China}}
\email{202241050020@hdu.edu.cn}

\author{Yaochen Han}
\affiliation{\institution{Approaching.AI}\city{Beijing}\country{China}}
\affiliation{\institution{Beihang University}\city{Beijing}\country{China}}
\email{hanyc@buaa.edu.cn}

\author{Yuening Zhu}
\affiliation{\institution{Tsinghua University}\city{Beijing}\country{China}}
\email{zhuyn25@mails.tsinghua.edu.cn}

\author{Jiaqi Liao}
\affiliation{\institution{Approaching.AI}\city{Beijing}\country{China}}
\affiliation{\institution{Beijing Institute of Technology}\city{Beijing}\country{China}}
\email{jiaqi.liao@bit.edu.cn}

\author{Xianglin Chen}
\affiliation{\institution{Approaching.AI}\city{Beijing}\country{China}}
\email{nl@approaching.ai}

\author{Zhiyuan Ai}
\affiliation{\institution{Approaching.AI}\city{Beijing}\country{China}}
\email{awake@approaching.ai}

\author{Yongwei Wu}
\affiliation{\institution{Tsinghua University}\city{Beijing}\country{China}}
\email{wuyw@tsinghua.edu.cn}

\author{Mingxing Zhang}
\affiliation{\institution{Tsinghua University}\city{Beijing}\country{China}}
\email{zhang_mingxing@mail.tsinghua.edu.cn}
\authornote{Corresponding author: Mingxing Zhang.\\Email: \nolinkurl{zhang_mingxing@mail.tsinghua.edu.cn}.}

\makeatletter
\def\@mkauthors{%
  \gdef\@currentauthors{}%
  \gdef\@currentaffiliation{}%
  \global\setbox\mktitle@bx=\vbox{%
    \noindent\unvbox\mktitle@bx
    \par\medskip
    \centering
    {\fontsize{10.75}{13}\selectfont\sffamily
      \mbox{Peilin Li}\textsuperscript{1,2},
      \mbox{Xingxing Hao}\textsuperscript{2,3},
      \mbox{Hongbo Kang}\textsuperscript{1},
      \mbox{Hongtao Chen}\textsuperscript{1,2},
      \mbox{Weiyu Xie}\textsuperscript{2},
      \mbox{Yujie Yang}\textsuperscript{2,6},
      \mbox{Bowen Wu}\textsuperscript{5,2},
      \mbox{Yaowei Zheng}\textsuperscript{4},
      \mbox{Huanming Shen}\textsuperscript{1,2},
      \mbox{Qingliang Ou}\textsuperscript{1,2},
      \mbox{Boxin Zhang}\textsuperscript{1,2},
      \mbox{Jingqi Tang}\textsuperscript{1,2},
      \mbox{Ziwei Yuan}\textsuperscript{1,2},
      \mbox{Jianwei Dong}\textsuperscript{1,2},
      \mbox{Jiaheng Dai}\textsuperscript{2},
      \mbox{Dongdong Kuang}\textsuperscript{4},
      \mbox{Zhangchi Feng}\textsuperscript{4},
      \mbox{Qianrui Yang}\textsuperscript{1},
      \mbox{Shaoyuan Chen}\textsuperscript{7},
      \mbox{Jiahao Wang}\textsuperscript{2,8},
      \mbox{Yaochen Han}\textsuperscript{2,4},
      \mbox{Yuening Zhu}\textsuperscript{1},
      \mbox{Jiaqi Liao}\textsuperscript{2,9},
      \mbox{Xianglin Chen}\textsuperscript{2},
      \mbox{Zhiyuan Ai}\textsuperscript{2},
      \mbox{Yongwei Wu}\textsuperscript{1},
      \mbox{Mingxing Zhang}\textsuperscript{1,*}\par}
    \smallskip
    {\small
      \mbox{\textsuperscript{1}Tsinghua University}\quad
      \mbox{\textsuperscript{2}Approaching.AI}\quad
      \mbox{\textsuperscript{3}Zhejiang University}\quad
      \mbox{\textsuperscript{4}Beihang University}\quad
      \mbox{\textsuperscript{5}Northwestern Polytechnical University}\quad
      \mbox{\textsuperscript{6}Harbin Institute of Technology, Shenzhen}\quad
      \mbox{\textsuperscript{7}DeepSeek-AI}\quad
      \mbox{\textsuperscript{8}Hangzhou Dianzi University}\quad
      \mbox{\textsuperscript{9}Beijing Institute of Technology}\par}
    \medskip
  }%
}
\makeatother

\renewcommand{\shortauthors}{Li et al.}

\begin{abstract}
Local fine-tuning of trillion-parameter Mixture-of-Experts (MoE) models on memory-constrained GPU–CPU systems is essential for privacy-sensitive adaptation. Existing heterogeneous systems rely on a GPU-centric offloading paradigm, which becomes PCIe-bound on sparse MoEs because sparse computation cannot hide full-model weight transfers. Prior work has discussed computing some experts on the CPU, but considered this approach impractical due to CPU computation capacity. In our profiling, computing experts on the CPU with production fine-tuning stacks (PyTorch with oneDNN) performs even worse than offloading due to severe CPU inefficiencies from layout conflicts and thread imbalance.

In this paper, we propose KTransformers-FineTune (KT-FT), a transparent framework that introduces a CPU–GPU co-computation paradigm to MoE fine-tuning. Rather than transferring weights over PCIe, KT-FT computes directly on host-resident parameters, resolving these CPU bottlenecks through a semantic-aware proactive layout engine and skew-tolerant dynamic thread scheduling. As a result, KT-FT outperforms offloading baselines by $2.5\times$–$21.2\times$ across diverse settings and scales to 16K contexts. To further accelerate end-to-end fine-tuning, KT-FT complements this design with LoRA Expert, an orthogonal algorithm–system co-design that exploits residual GPU memory. KT-FT integrates into HuggingFace and LlamaFactory with minimal code changes, supporting LoRA, full-parameter fine-tuning, and reinforcement learning in real-world deployments.
\end{abstract}

\keywords{mixture-of-experts, GPU/CPU hybrid fine-tuning, large language models, LoRA fine-tuning, system-algorithm co-design}

\hypersetup{
  pdftitle={KTransformers-FineTune: Beyond Offload with Layout-Aware and Schedule-Optimized Heterogeneous MoE Fine-Tuning},
  pdfauthor={Peilin Li, Xingxing Hao, Hongbo Kang, Hongtao Chen, Weiyu Xie, Yujie Yang, Bowen Wu, Yaowei Zheng, Huanming Shen, Qingliang Ou, Boxin Zhang, Jingqi Tang, Ziwei Yuan, Jianwei Dong, Jiaheng Dai, Dongdong Kuang, Zhangchi Feng, Qianrui Yang, Shaoyuan Chen, Jiahao Wang, Yaochen Han, Yuening Zhu, Jiaqi Liao, Xianglin Chen, Zhiyuan Ai, Yongwei Wu, and Mingxing Zhang}
}

\maketitle
\pagestyle{plain}

\section{Introduction}\label{sec:introduction}

Post-training foundation models on proprietary, domain-specific data \cite{wang_rewardds_2025,huang_middle_2025}, such as healthcare records \cite{li_llamacare_2024,wang_towards_2025,gema_parameter-efficient_2024} and financial ledgers \cite{jiang_intellichain_2025,olariu_evaluating_2023,wu_bloomberggpt_2023}, is essential for customizing models in both academic research and enterprise deployment. Because of data privacy, regulatory compliance, and intellectual property constraints, these workloads must often execute strictly on local, on-premises infrastructure~\cite{huang_middle_2025}. Meeting such locality requirements with GPU-only clusters is prohibitive for frontier trillion-parameter Mixture-of-Experts (MoE) models (e.g., Kimi K3 \cite{kimi_k3_2026}, GLM-5.3 \cite{glm5_team_2026}, and DeepSeek-V4 \cite{deepseek_v4_2026}). Full-parameter fine-tuning inflates memory demands by up to 9$\times$ over inference \cite{zheng_llamafactory_2024}, requiring tens of terabytes (TB) of GPU memory. Even parameter-efficient fine-tuning (PEFT) methods such as LoRA~\cite{hu_lora_2021} demand 2--3~TB of aggregate GPU memory, translating to over thirty H100 GPUs and millions of dollars in on-premises hardware. Moreover, high-capacity HBM GPUs remain supply-constrained, and unavailable via short-term leases for private clusters, leaving model customization out of reach for most research labs~\cite{borzunov-etal-2023-petals} and medium-sized enterprises~\cite{stogiannidis-etal-2023-cache}.  GPU memory-efficient systems are therefore urgently needed.

\begin{figure}[!t]
  \centering
  \includegraphics[width=0.95\columnwidth]{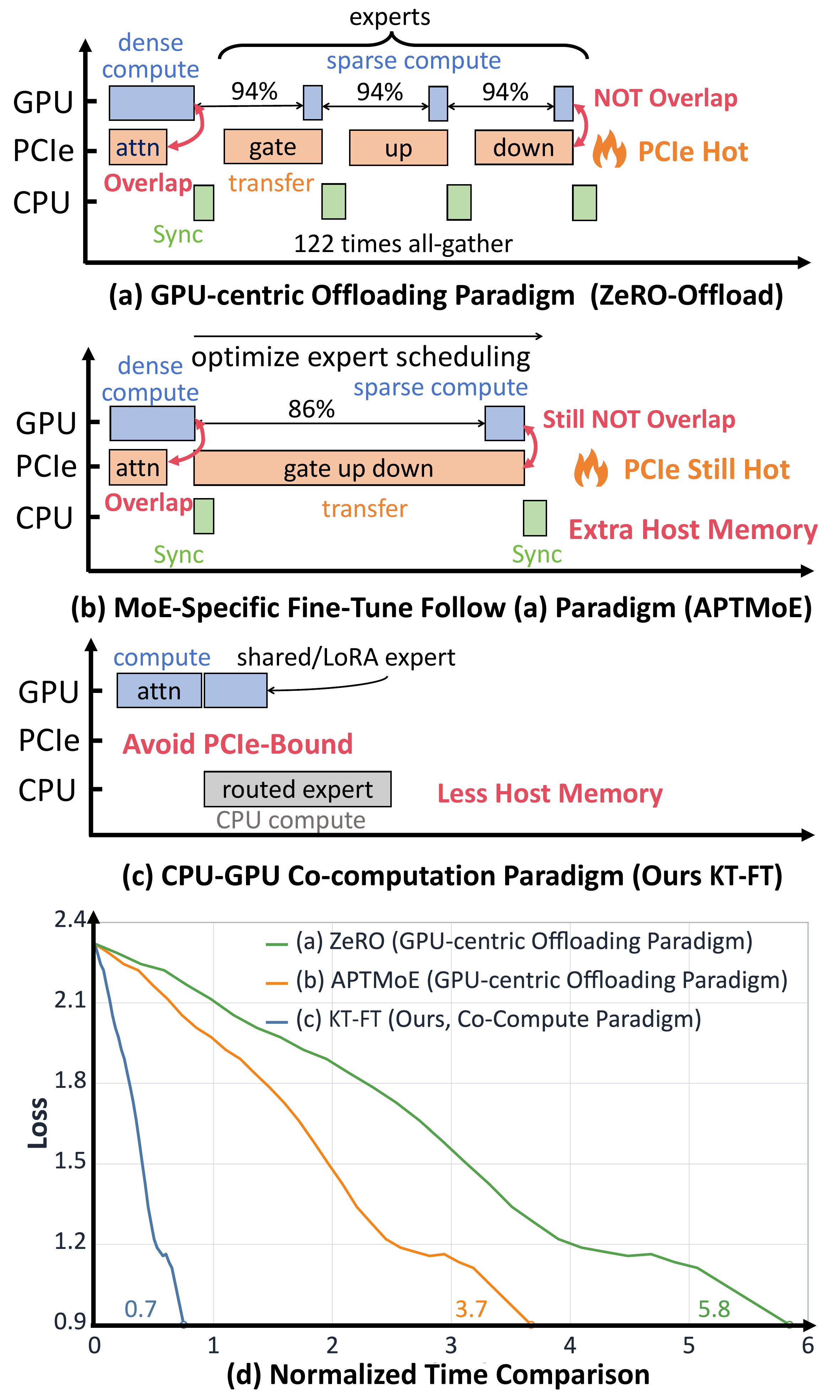}
  \caption{GPU-centric offloading paradigms (a-b) versus KT-FT's co-computation paradigm (c). Attention is abbreviated as attn.}
  \Description{A composite figure illustrating why sparse MoE fine-tuning breaks the assumptions of the conventional CPU--GPU offload paradigm and how recent systems refine offloading granularity and scheduling. Panel (d) plots loss against normalized time for the three execution methods.}
  \label{fig:offloading-limits}
\end{figure}

To overcome GPU memory limits, prior fine-tuning systems such as ZeRO-Offload~\cite{rajbhandari_zero-infinity_2021,ren_zero-offload_2021} and StrongHold~\cite{noauthor_stronghold_nodate} adopt a \emph{\textbf{GPU-centric offloading paradigm}}. They retain model states in host DRAM, stream active weights to the GPU over PCIe, and compute each layer on the GPU to exploit its high compute capacity. This paradigm works well when fine-tuning dense models, as every token activates all parameters, keeping execution compute-bound and providing ample computation time for prefetching to hide PCIe weight-transfer latency.

However, GPU-centric offloading breaks down for sparse MoE models.
During MoE fine-tuning, each token activates roughly 5\% of the parameters in DeepSeek-V3.1-671B~\cite{deepseek_v3_2024}, reducing total computation by about $20\times$ compared to an equivalently sized dense model.
Yet across a training batch, dispersed token routing can still activate nearly all experts, so offloading systems that reload weights for both forward and backward passes can stream almost the entire model over PCIe twice per step.
In our profile of this model, ZeRO-Offload transferred roughly 2.6~TB of weights per step.
Recent MoE-specific offloading systems~\cite{kim_es-moe_2024,yu_moesys_2024,noauthor_aptmoe_nodate} follow this GPU-centric paradigm, using fine-grained expert scheduling to overlap transfers with GPU computation.
Nevertheless, these optimizations target the wrong bottleneck.
As Figure~\ref{fig:offloading-limits}b shows, sparse computation still cannot hide the remaining PCIe transfers. In our APTMoE profile on an RTX~4090, weight transfers and synchronization accounted for 86\% of step time, while GPU utilization was only 0.8\%.

Even with ideal scheduling and a PCIe~5.0 $\times$16 link at its 64~GB/s peak, fetching all of DeepSeek-V3.1-671B's BF16 weights once in each of the forward and backward passes takes over 40~s per step.
With a single 4K-token sequence, this transfer time caps training throughput at roughly 98~tokens/s, corresponding to an estimated 7.8\% of the RTX~4090's peak compute throughput.
While a longer context could amortize weight transfers, it requires fitting more activations in GPU memory.
In our single-node measurements, the offloading baselines reached at most a 4K context, whereas at 8K only KT-FT completed the step (\S\ref{sec:end-to-end-performance}).

A way to break this PCIe ceiling is to compute sparse experts directly on CPU, where their weights already reside, eliminating weight transfers to GPU. Yet even on optimized CPU fine-tuning stacks (PyTorch with oneDNN), CPU execution yields lower end-to-end throughput than GPU-centric offloading. Our profiling traces this slowdown to two causes.

First, fine-tuning introduces memory layout conflicts. For instance, unlike forward-only inference, fine-tuning reuses the same parameters across forward, backward, and optimizer stages, each requiring a distinct packed layout to sustain high CPU compute utilization. Conventional approaches face a three-way trade-off: retaining a single layout degrades GEMM throughput by roughly 52\%, duplicating weights in multiple formats inflates host DRAM, and reformatting tensors on-the-fly stalls the critical path.

Second, domain-specific MoE fine-tuning amplifies expert load imbalance, exposing limitations in existing thread schedulers. Unlike pre-training over broad corpora, fine-tuning on downstream datasets skews routing heavily toward hot experts while leaving a long tail of cold experts. Existing CPU runtimes apply a uniform scheduling policy across all experts, typically either scheduling at expert granularity or parallelizing within individual experts. However, inter-expert scheduling turns hot experts into stragglers, whereas intra-expert parallelism incurs dispatch overhead on cold experts.

To effectively scale MoE fine-tuning to trillion-parameter models, we present KT-FT, a transparent execution engine for memory-constrained GPUs that introduces a \emph{\textbf{CPU--GPU co-computation paradigm}} to eliminate full-model weight transfers. This paradigm aligns each operator with its best-suited hardware: the GPU executes compute-bound attention layers, while the CPU evaluates memory-bound sparse MoE layers directly in host DRAM using AVX and AMX extensions. To resolve the CPU bottlenecks above and make CPU--GPU co-computation practical, KT-FT builds on two core mechanisms:

\noindent\textbullet\enspace
\textbf{Semantic-Aware Proactive Layout Engine.} KT-FT exposes each tensor's execution stage and parameter role so the runtime can anticipate upcoming layout requirements. Guided by these semantics, an asynchronous cross-layer pipeline converts weights ahead of use, enabling each stage to run with its optimal memory layout while avoiding weight duplication and hiding CPU conversion behind GPU attention computation.

\noindent\textbullet\enspace
\textbf{Skew-Tolerant Dynamic Thread Scheduler.} Guided by routed token counts, KT-FT workers dynamically share fine-grained tasks across experts. Multiple workers concurrently claim costly hot-expert tasks to reduce tail latency, while batching cold-expert tasks to amortize dispatch overhead.

Across near-trillion-class MoE models, KT-FT outperforms an optimized PyTorch(oneDNN) co-computation implementation by 13.8$\times$ on DeepSeek-V3.1-671B, delivers 2.5$\times$--21.2$\times$ higher throughput than offloading systems, and scales to 16K contexts without out-of-memory errors. KT-FT enables BF16 LoRA fine-tuning of the DeepSeek-V3.1-671B with 2K contexts using only 10~GB per GPU on 8-GPU node.

Beyond per-step throughput, end-to-end fine-tuning efficiency is measured by Time-to-Quality (TTQ)~\cite{10.1145/3352020.3352024,Coleman2017DAWNBenchA,mattson2020mlperftrainingbenchmark}, which is the wall-clock time required to reach a target model quality (e.g., validation loss) and is equal to the product of steps-to-quality and time-per-step. KT-FT's execution engine, as before, reduces time-per-step without modifying the fine-tuning algorithm. To further minimize TTQ, we exploit the small residual VRAM typically under 3\,GB, left after allocating the GPU working set. However, system-only mechanisms yield limited benefits under this memory budget, reducing TTQ by less than 20\%. Specifically, dynamic expert transfer incurs high PCIe and layout overheads, whereas static placement caches only a small subset of routed experts. Achieving larger TTQ reductions, therefore, requires algorithm-system co-design.

A direct algorithmic idea is to spend this residual VRAM on additional trainable parameters on the GPU, such as scaling the LoRA rank of shared expert. In practice, this yields limited gains because fine-tuning updates remain heavily dominated by LoRA of routed experts. KT-FT instead allocates residual VRAM to LoRA Expert (LE), an orthogonal co-design that introduces a routing-independent adaptation branch executed on the GPU for every token. Algorithmically, this dense shared path mitigates the update imbalance of routed experts and improves data utilization, reducing steps-to-quality. LE is independent of the underlying adapter update rule and integrates cleanly with diverse variants, such as Standard LoRA~\cite{hu_lora_2021}, PLoP~\cite{hayou_plop_2026}, AltLoRA~\cite{yu_altlora_2025}, and Bi-LoRA~\cite{liu_bilora_2026}. In evaluation, reallocating 1.2\,GB of residual VRAM to LE achieves at least a $1.9\times$ TTQ speedup over equal-budget baselines across diverse LoRA variants and workloads.

We implement KT-FT as a transparent execution engine integrated with HuggingFace Accelerate \cite{accelerate} and LlamaFactory \cite{zheng_llamafactory_2024} without requiring users to rewrite code. It supports LoRA fine-tuning, full-parameter fine-tuning, and reinforcement learning workflows and has been adopted across open-source communities, enterprise deployments, foundation model teams, and academic research labs (\S\ref{sec:deployments}). In an enterprise production deployment, running KT-FT on 8 RTX~4090 GPUs is 1.6$\times$ faster than LlamaFactory (w/o KT-FT) on 16 A100 GPUs and reduces per-iteration compute cost by 81.5\%.

\section{Motivation}\label{sec:background}

\subsection{The Limits of Offloading in Sparse MoE Systems}\label{sec:offloading-limits}

Dense-model offloading systems such as ZeRO-Offload~\cite{ren_zero-offload_2021,rajbhandari_zero-infinity_2021} and StrongHold~\cite{noauthor_stronghold_nodate} stall on PCIe during MoE fine-tuning because sparse routing reduces per-token GPU computation without proportionally reducing weight transfers.
An MoE model activating about 5\% of parameters per token performs roughly 20$\times$ less computation than a similarly sized dense model, leaving too little GPU work to hide transfer latency and synchronization.
Yet in a separate Qwen3.5-397B routing trace (Figure~\ref{fig:expert-token-dist}), each token selects 10 of 512 experts per layer, while one batch touches 94\% of all layer--expert pairs across 60 layers.
Any touched expert assigned to the GPU whose weights reside only in host memory must be fetched to process its tokens.
In our ZeRO-Offload run, each step issues 122 all-gathers, and weight transfers take 88\% of step time.

MoE-specific GPU-centric offloading systems target small fragmented transfers, collective synchronization, and token dispatch via expert streaming, prefetching, and pipelining~\cite{kim_es-moe_2024,yu_moesys_2024,noauthor_aptmoe_nodate}.
While these optimizations can improve overlap, they do not eliminate data movement. Any GPU-executed expert absent from GPU memory still requires fetching its weights from CPU memory.
APTMoE~\cite{noauthor_aptmoe_nodate}, for instance, runs lightly loaded experts on the CPU during forward and backward passes to overlap with GPU computation, while retaining a GPU-driven loading and execution pipeline.
Its implementation invokes experts individually via PyTorch(oneDNN) CPU operators.
In our APTMoE profile, fewer than 10\% of cold experts fill the CPU time available during GPU execution, shifting only little expert work to the CPU and keeping PCIe traffic heavy.
Weight transfers and synchronization consume 86\% of step time, while GPU utilization is just 0.8\%.

Calculation shows that even with an ideal scheduler and perfect overlap, GPU computation cannot hide the weight transfers. For 1 billion BF16 parameters, the total amount of data transferred during the forward and backward passes is 4~GB. At the theoretical peak bandwidth of PCIe 5.0 $\times$16 (64~GB/s), this transfer takes 62.5~ms. The total computation time for the corresponding forward and backward passes is an estimated 2.8~ms on the RTX 5090, making the transfer more than $22\times$ as long as the GPU computation. More generally, the offload paradigm must transfer at least two full copies of the model weights ($2|W|$) during each training step. For DeepSeek-671B, $2|W| \approx 2{,}684\,\mathrm{GB}$ in BF16. This transfer takes about 42 seconds at the same theoretical peak bandwidth. At 2K tokens per step, the transfer bottleneck limits throughput to roughly 48 tokens/s and the theoretical utilization of the RTX 5090 to 3.9\%. Thus, our co-computation paradigm needs to avoid transfers of expert weights.

KT-FT replaces weight transfers with host-side execution. For each MoE layer in DeepSeek-671B, transferring the BF16 weights of 8 experts twice would take roughly 22~ms ($T_{\mathrm{transfer}}$), while CPU expert computation takes 5.8~ms ($T_{\mathrm{CPU\ compute}}$). Accordingly, the critical-path budget for the same expert work is $T_{\mathrm{CPU\ compute}} + T_{\mathrm{layout}} + T_{\mathrm{schedule}} < T_{\mathrm{transfer}}$.
In other words, layout and synchronization overhead must together remain below the time saved by replacing the transfer of expert weights with local CPU computation. Our profiling shows that $T_{\mathrm{layout}}$ stems from incompatible layouts required by different tensor semantics, forcing computation with poor cache locality or layout conversions during fine-tuning (\S\ref{sec:layout-conflicts}). $T_{\mathrm{schedule}}$ stems from scheduling and synchronization overheads caused by CPU workload imbalance under routing skew (\S\ref{sec:routing-skew}).

\subsection{Memory Layout Conflicts}\label{sec:layout-conflicts}

The CPU--GPU co-computation paradigm mitigates the PCIe bottlenecks by computing expert layers on the CPU. Inference engines such as KTransformers and Fiddler \cite{chen_16_2025, kamahori_fiddler_2025} successfully exploit CPU extensions such as AVX/AMX for this purpose. KTransformers packs CPU weights and schedules work across experts for the forward pass. Extending the same paradigm to fine-tuning, however, introduces serious system bottlenecks. Unlike forward-only inference, fine-tuning requires both forward and backward passes through a multistage computation graph. The graph contains tensors with different lifetimes and precisions, including low-precision frozen base weights, high-precision trainable LoRA parameters, and mixed-precision optimizer states. These tensors must persist across execution stages, but the memory access pattern best suited to each tensor changes with the execution stage and target hardware. These changes create memory layout conflicts that contribute to $T_{\mathrm{layout}}$. Resolving these conflicts globally is therefore necessary to sustain high CPU utilization.

\begin{figure}[t]
  \centering
  \includegraphics[width=\linewidth]{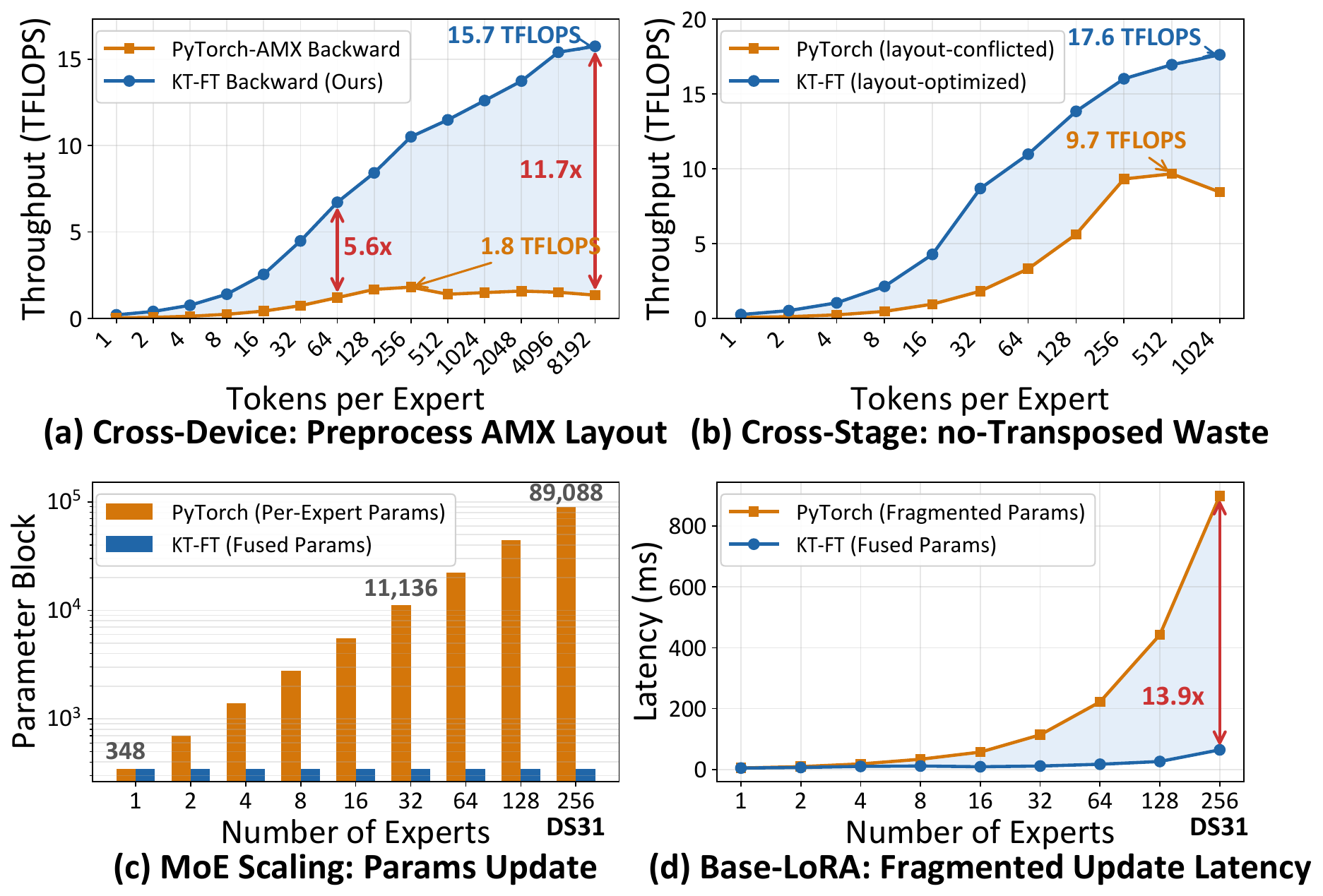}
  \caption{Memory layout conflicts and their effects on MoE fine-tuning. (a) End-to-end MoE backward-pass throughput under the cross-device layout requirement; (b) expert GEMM throughput under the cross-stage layout requirement; (c) parameter block counts and (d) optimizer step latency comparing fragmented vs. fused LoRA layouts. All measurements use a DeepSeek-V3.1 (DS31) configuration.}
  \Description{A four-panel comparison of KT-FT and PyTorch that reports end-to-end MoE backward-pass throughput across devices, expert-GEMM throughput across execution stages, parameter-block count, and optimizer-step latency.}
  \label{fig:layout-conflicts}
\end{figure}

\noindent \textbf{Cross-Device Layout Conflicts.} Hardware heterogeneity creates a layout conflict at the device boundary, where GPU and CPU kernels require different tensor layouts. GPU Tensor Cores operate efficiently on row-major arrays. Efficient AVX/AMX execution on the CPU requires VNNI blocks that keep the reduction dimension contiguous and store BF16 values in pairs. The PyTorch implementation \cite{10.5555/3454287.3455008} stores all weight matrices in row-major format, so the output dimension is contiguous in memory but the reduction dimension is not. Consequently, every GEMM invocation uses strided loads to access non-contiguous memory, reducing cache utilization and the fraction of valid elements in each tile. Figure~\ref{fig:layout-conflicts}a shows the effect on end-to-end MoE backward-pass throughput: PyTorch reaches at most 1.8 TFLOPS and falls below 50 GFLOPS at small per-expert batch sizes. KT-FT converts weights to VNNI block layouts at load time and keeps these layouts throughout fine-tuning. This removes the per-call cost of strided memory access. It reaches 15.7 TFLOPS, up to 11.7$\times$ the throughput of the PyTorch baseline.

\noindent \textbf{Cross-Stage Layout Conflicts.} Forward and backward computation have incompatible layout requirements even on the same device. The forward pass uses VNNI blocks, but the transposed GEMMs in the backward pass cannot use the same layout directly. VNNI blocks store BF16 values in pairs along the reduction dimension. A straightforward approach is to change only the strides, but this does not produce the layout required by the transposed GEMMs. The weights must therefore be unpacked, transposed, and repacked. Existing engines either retain an additional representation for transposed access, doubling host memory by 2~TB at trillion parameter scale, or use a single layout that is suboptimal for both passes. To avoid weight duplication, PyTorch(oneDNN) keeps a single row major layout for forward and backward computation. In Figure~\ref{fig:layout-conflicts}b, the orange curve falls to 57 GFLOPS at small batch sizes and peaks at 9.7 TFLOPS. At 1K tokens per expert, PyTorch achieves 52\% lower throughput than KT-FT. KT-FT instead uses the packed layout required by each access direction. Forward and backward GEMMs therefore use only their respective VNNI block layouts, allowing KT-FT to sustain high hardware utilization and reach up to 17.6 TFLOPS in either direction (Figure~\ref{fig:layout-conflicts}b, blue curve).

\noindent \textbf{LoRA Parameter Layout Conflicts.} Applying LoRA to MoE models creates parameter fragmentation. Each expert has separate LoRA matrices for its gate, up, and down projections. The forward and backward passes use these matrices for per-expert GEMMs, while optimizer updates benefit from fused contiguous storage across experts. These requirements create a layout conflict between matrix computation and parameter updates. For DeepSeek-671B with 256 experts, Figure~\ref{fig:layout-conflicts}c shows that parameter block count increases by 256$\times$ relative to a fused layout. Updating fragmented blocks separately makes kernel launch overhead the dominant update cost and reduces effective memory bandwidth. Figure~\ref{fig:layout-conflicts}d shows that optimizer step latency increases to 899 ms. Using this fused layout reduces it to 65 ms, a 13.9$\times$ improvement.

\subsection{Workload Imbalance and Synchronization Overhead}\label{sec:routing-skew}

\begin{figure}[t]
    \centering
    \includegraphics[width=\linewidth]{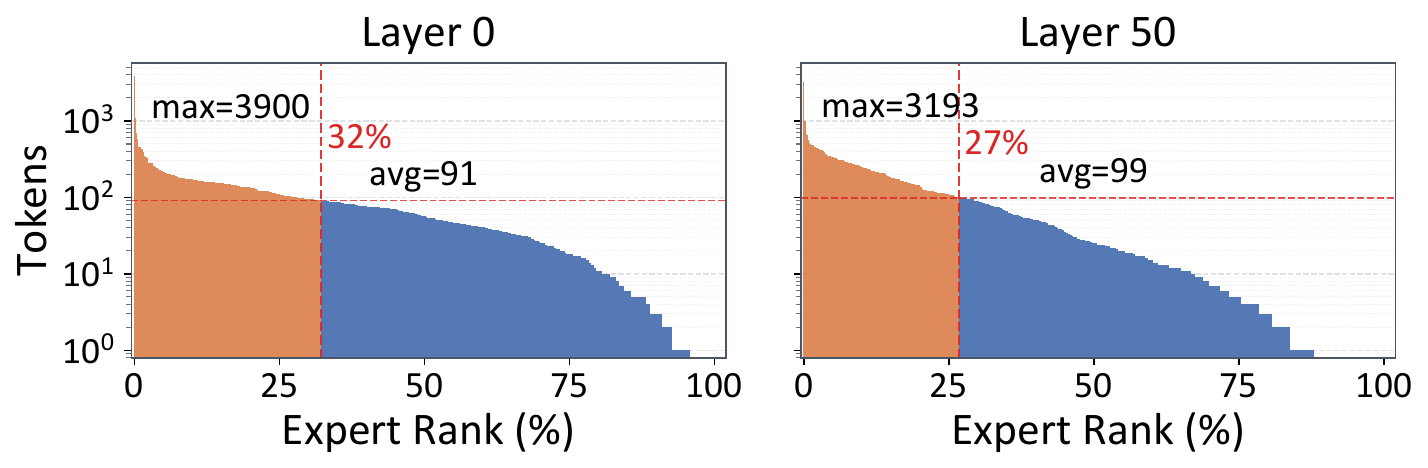}
    \caption{Token distributions across routed experts in Qwen3.5-397B at a sequence length of roughly 4K tokens. Layers 0 and 50 are representative of the routing skew observed across all layers.}
    \Description{Expert token distributions for Layers 0 and 50 of Qwen3.5-397B.}
    \label{fig:expert-token-dist}
\end{figure}

Existing CPU runtimes can execute multiple experts in parallel and split a single expert across threads. However, fine-tuning on domain-specific datasets causes heavy expert routing skew~\cite{wang-etal-2024-expert,wei2025hellora}, making it difficult to parallelize expert computation efficiently on CPUs.
Figure~\ref{fig:expert-token-dist} shows this skew in layers 0 and 50 of Qwen3.5-397B on a sequence of roughly 4K tokens from the CoSER~\cite{pmlr-v267-wang25dk} dataset. With 10 of 512 experts activated per token, the busiest expert receives up to 3,900 tokens, over $40\times$ the mean, while many experts receive only a few.

Under this skew, neither parallelizing across whole experts nor parallelizing one expert at a time works well. Assigning each whole expert to a single worker thread turns a hot expert into a straggler, leaving other cores idle until that thread finishes. Conversely, PyTorch(oneDNN) fine-tuning baseline runs experts sequentially and parallelizes each expert GEMM across CPU threads. However, cold experts have too few token rows to amortize a thread pool dispatch, and that cost accumulates across many cold experts.

To combine both forms of parallelism, thread schedulers designed for inference, such as KTransformers~\cite{chen_16_2025}, tile individual expert GEMMs and dynamically schedule tiles from multiple experts across worker threads. However, even with dynamic tile scheduling, routing skew still causes load imbalance because workers claim several ready tiles in one dequeue to amortize queue access. Under heavy skew, tiles from hot experts take much longer to run than tiles from cold experts. If a worker's final dequeue includes several costly tiles from hot experts, other workers run out of work and sit idle while it finishes them. In our profiling on the CoSER dataset, this tail accounts for up to 47\% of step time. Alternatively, claiming a single tile per dequeue avoids this tail by leaving costly tiles available to idle peers, but forces every short tile from a cold expert to pay for a separate queue access, raising dispatch overhead to 12\% of step time.

Beyond forward-only inference, fine-tuning also introduces an extra scheduling cost in the backward pass. Autograd tracks separate backward operations for experts and LoRA projections. Although low rank projections perform little arithmetic, each operation still incurs metadata, graph traversal, and gradient synchronization overhead.

KT-FT addresses these bottlenecks by reusing each expert's routing token count to choose claim granularity according to task cost, even after tasks are already partitioned across experts. Workers claim costly tiles from hot experts one at a time, letting multiple threads process different tiles of the same hot expert concurrently, while claiming several short tasks from cold experts together to amortize dispatch. Scheduling explicit backward tasks for experts and LoRA projections in the same queue further reduces autograd overhead for each operation.

\section{KT-FT Design}\label{sec:design}

\subsection{System Overview}\label{sec:system-overview}

\begin{figure}[t]
    \centering
    \includegraphics[width=\linewidth]{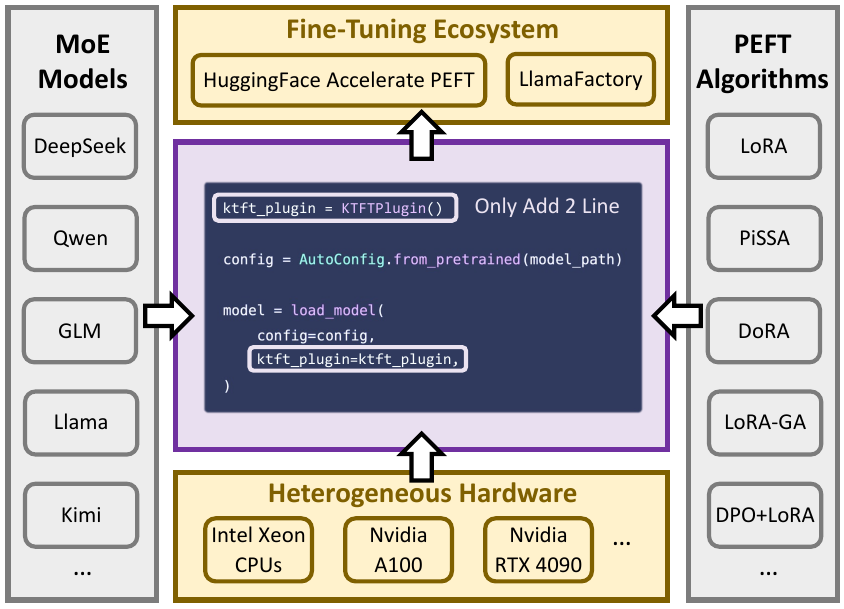}
    \caption{KT-FT's integration with the fine-tuning ecosystem.}
  \Description{KT-FT connects MoE models, fine-tuning frameworks, PEFT algorithms, and heterogeneous hardware.}
  \label{fig:ecosystem-overview}
\end{figure}

\begin{figure*}[t]
    \centering
    \includegraphics[width=\textwidth]{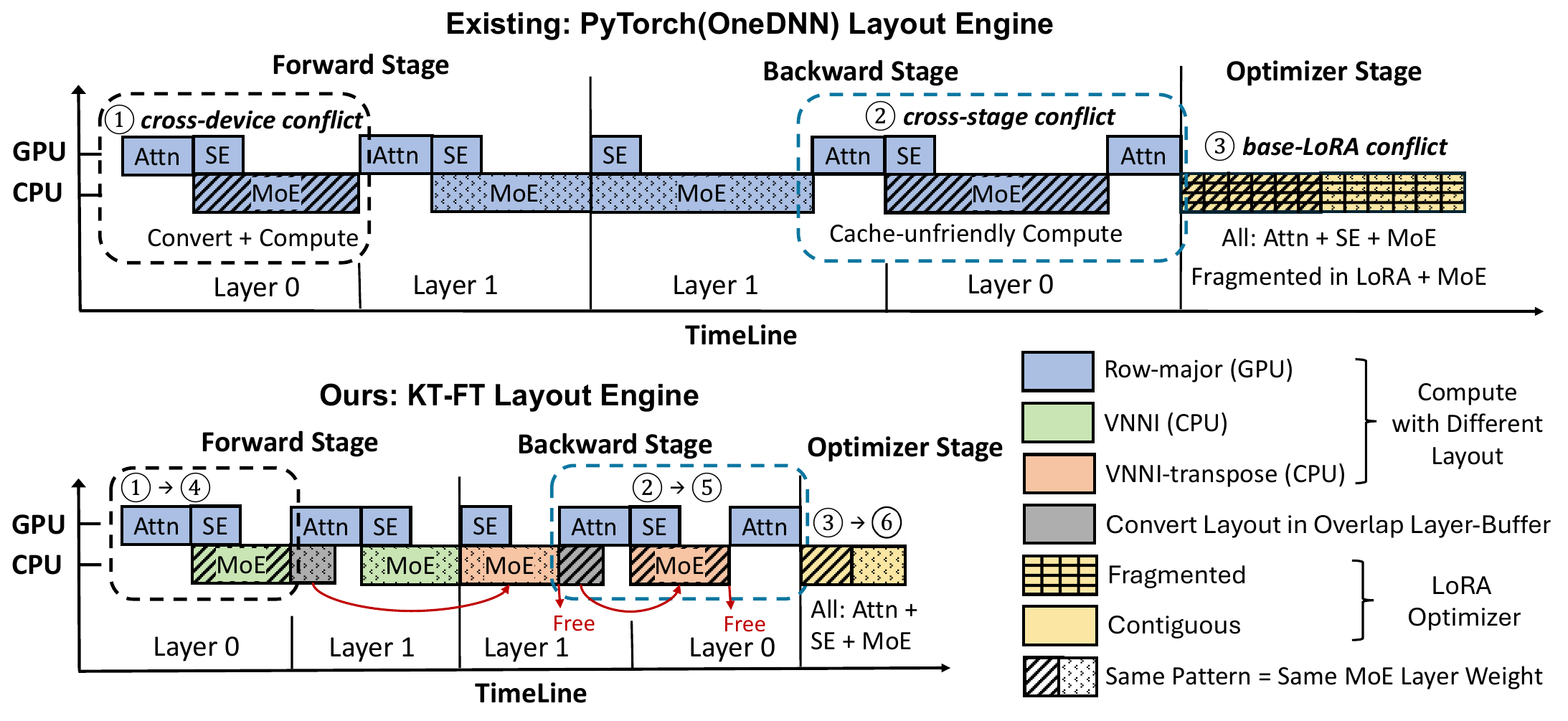}
    \caption{Execution timeline of the Semantic-Aware Proactive Layout Engine. Colored blocks represent forward, backward, and optimizer computation, where color denotes the weight layout and pattern identifies the same MoE layer's weights across stages. Attn represents attention, SE represents shared expert, MoE represents mix-of-routed experts.}
  \Description{Two timelines compare KT-FT with PyTorch using oneDNN during forward, backward, and optimizer stages. Matching patterns identify the weights of the same MoE layer across stages.}
  \label{fig:system-overview}
\end{figure*}

KT-FT provides efficient, end-to-end MoE fine-tuning on heterogeneous CPU--GPU platforms through a transparent execution engine. It integrates with HuggingFace Accelerate and LlamaFactory for fine-tuning and reinforcement learning workflows. KT-FT supports full-parameter fine-tuning and all PEFT methods available in the HuggingFace ecosystem, including LoRA and its variants. The backend supports Intel and AMD CPUs with AVX2, AVX-512, or AMX extensions. As shown in Figure~\ref{fig:ecosystem-overview}, users add only two lines to their code in the \texttt{load\_model}, enabling KT-FT to take over execution. KT-FT hides the hardware complexity, while users launch fine-tuning tasks with a bash command just like before.

Behind this interface, KT-FT uses Fully Sharded Data Parallel (FSDP) \cite{zhao_pytorch-fsdp_2023} to run attention computations on the GPU. KT-FT executes routed experts on the CPU to avoid transferring expert weights, using its layout engine and thread scheduler to reduce layout and synchronization overheads. On each node, rank 0 directs activations and output gradients from all GPU ranks to the CPU expert runtime. This runtime alone owns routed weights and temporary buffer.

The Semantic-Aware Proactive Layout Engine selects tensor formats at allocation time according to each tensor's role in fine-tuning (\S\ref{sec:layout-engine}). Its proactive pipeline converts weights between forward and backward layouts before use, overlapping conversion with GPU computation via a small host buffer that typically occupies less than 2\% of model weight storage. To support batched updates, the engine also packs LoRA parameters and optimizer states across experts into contiguous buffers, while exposing expert parameters for forward and backward passes through zero-copy tensor views.

While the layout engine improves data access efficiency, skewed token routing still causes computation imbalance across CPU threads. The Skew-Tolerant Dynamic Thread Scheduler decomposes each expert's forward and backward passes into fine-grained tasks operating directly on these layouts (\S\ref{sec:thread-scheduling}). It partitions base-weight computation along weight dimensions to avoid repeated weight reads, and LoRA computation along the sequence dimension to reuse cached LoRA weights. A shared queue and dynamic work stealing then distribute these tasks across CPU workers.

\subsection{Semantic-Aware Proactive Layout Engine}\label{sec:layout-engine}

The semantic-aware memory pool assigns tensor layouts by role and execution stage, while the proactive pipeline converts parameters ahead of use with only one persistent copy per expert weight. For LoRA, the contiguous layout serves both sequential access during optimizer updates and per-expert access during forward and backward computation.

\noindent \textbf{Semantic-Aware Memory Pool.} Parameter storage formats do not match the layouts optimal for computational efficiency and cache locality. Such mismatches include cross-device conflicts, where CPU MoE kernels perform best with a layout different from the stored weight format, and cross-stage conflicts, where a layout suited to forward pass has poor cache locality in the backward pass. Figure~\ref{fig:system-overview} \textcircled{\footnotesize{1}} shows the cross-device case, in which PyTorch(oneDNN) stores tensors in row-major format (blue), whereas CPU matrix coprocessors require VNNI layout. Repacking these tensors during execution is memory-bound, and it repeatedly stalls computation.

KT-FT uses a semantic-aware memory pool to resolve this mismatch. Tensor formats are selected at allocation time. The pool groups tensors by role in the computational graph rather than by allocation lifetime: frozen weights for forward and backward passes, trainable LoRA parameters and optimizer states for individual experts, and temporary activation buffers.

Each memory pool specifies an allocation policy and the data format best suited to target hardware and execution stage. For CPU forward pass, Layer 0 pool in Figure~\ref{fig:system-overview} \textcircled{\footnotesize{4}} allocates weights in VNNI blocks (green), so AMX instructions can use them directly. For backward pass, the same weights are stored in transposed VNNI blocks (peach) to optimize cache locality during gradient computation. Selecting layouts according to tensor semantics at allocation time removes repeated format conversions from the GEMM execution path.

\noindent \textbf{Proactive Layout Pipeline.} While the memory pool selects optimal layout for each phase, transitioning between forward and backward passes still requires layout conversion (Figure~\ref{fig:system-overview} \textcircled{\footnotesize{2}}). Unlike a row-major layout, which can be transposed simply by swapping row and column dimensions, VNNI-packed weights must be unpacked, transposed, and repacked, adding latency when performed on the fly. Precomputing and storing both layouts avoids this latency but doubles weight memory, requiring an additional 1--2~TB of host memory for trillion-parameter models. In contrast, KT-FT bounds extra weight storage to a single layer of routed expert weights at a time, which is only 20~GB for DeepSeek-671B in BF16.

Specifically, after MoE backward for layer $i+1$ finishes, CPU threads repack layer $i$'s expert weights into a shared transposed VNNI buffer, overlapping this conversion with GPU attention backward for layer $i+1$ (Figure~\ref{fig:system-overview} \textcircled{\footnotesize{5}}). Once MoE backward for layer $i$ finishes reading this buffer, KT-FT immediately frees it for reuse. Under gradient checkpoint\cite{chen2016sublinear}, repacking out of place preserves the forward VNNI weights required for recomputation. In our DS-31 profile, GPU attention backward fully hides CPU repacking at context lengths as short as 14 tokens, far below common conversation lengths.

\begin{figure}[t]
    \centering
    \includegraphics[width=\linewidth]{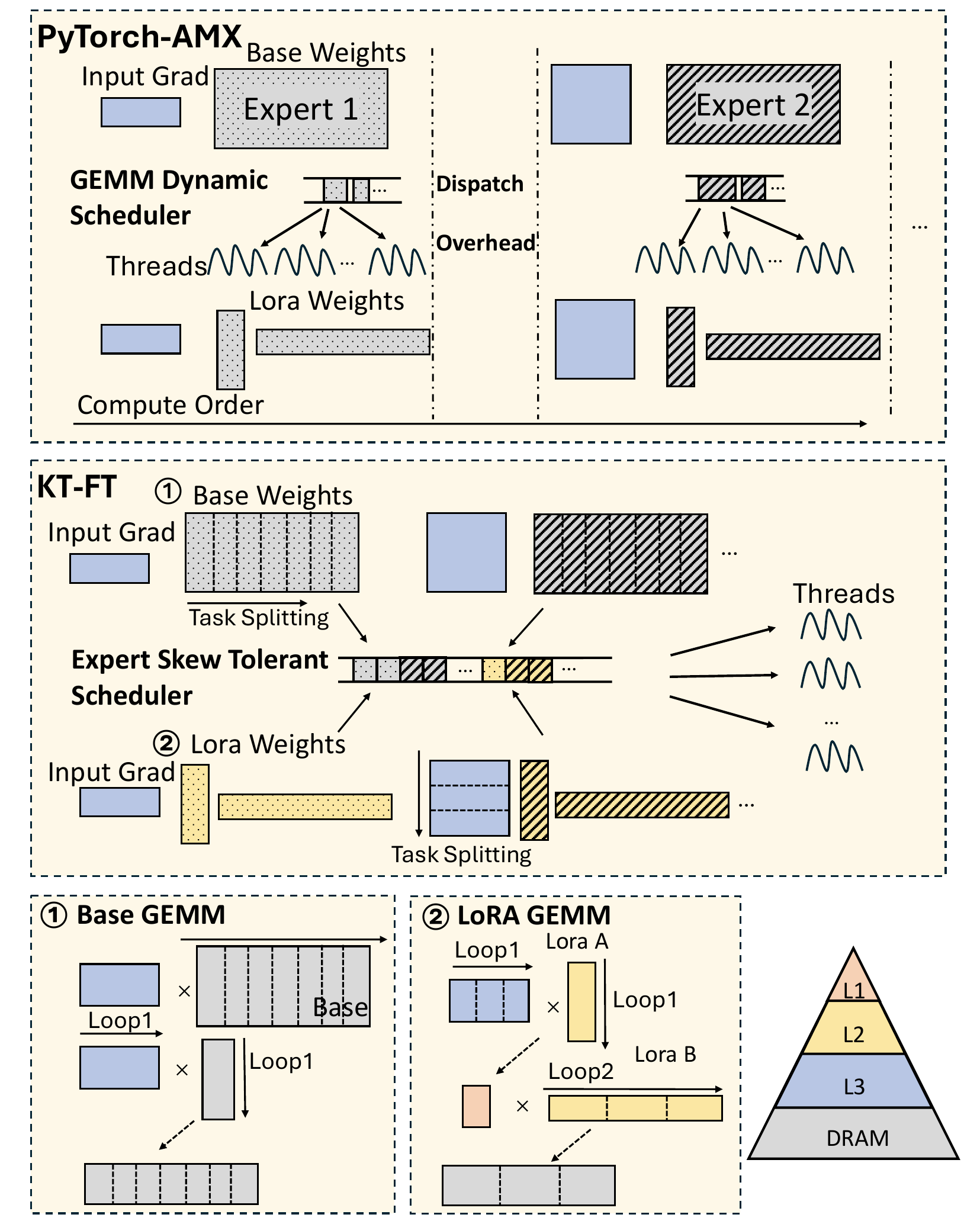}
    \caption{The upper panel shows PyTorch(oneDNN) executing experts sequentially and parallelizing each GEMM across CPU threads. The lower panels show how KT-FT designs scheduling for skewed fine-tuning workloads, dividing base-weight and LoRA computation into a shared pool of tasks according to their memory behavior.}
    \Description{Expert scheduling and task splitting for base-weight and LoRA computation across CPU worker threads.}
    \label{fig:dynamic-scheduler}
\end{figure}

\noindent \textbf{Contiguous Layout for LoRA Optimizer Updates.} At trillion-parameter scale, LoRA parameters across tens of thousands of experts span more than 100{,}000 separate blocks. The compute-bound forward and backward passes hide the latency of scattered accesses, whereas the memory-bound, write-intensive optimizer step is bottlenecked by poor spatial locality and pointer chasing (Figure~\ref{fig:system-overview} \textcircled{\footnotesize{3}}).

KT-FT uses contiguous layout to address this memory bandwidth bottleneck. Figure~\ref{fig:system-overview} \textcircled{\footnotesize{6}} shows how KT-FT packs LoRA parameters and optimizer states across experts into large contiguous buffers (orange) for sequential access and batched updates using vectorized operations. During forward and backward passes, the semantic-aware memory pool provides contiguous tensor views of each expert's parameters. The views require no data copies and preserve the data structures and formats used for forward and backward computation, while the optimizer accesses contiguous memory.

\subsection{Skew-Tolerant Dynamic Thread Scheduler}\label{sec:thread-scheduling}

KT-FT uses a shared queue of ready tasks from all active experts in both passes (Figure~\ref{fig:dynamic-scheduler}). Each worker can serve different experts, and several workers can execute distinct tasks from one expert. Table~\ref{tab:task-decomposition} shows the task decomposition along the token ($Q$), active expert ($|\mathcal{A}|$), and tile ($P$) dimensions.

\begin{table}[t]
\centering
\caption{Representative task decomposition for the forward and backward passes.
$|\mathcal{A}|$ is the number of active experts, and $P$ is the number of tiles per expert determined by the AMX kernel. $Q$ is the token count, and $N_t$ is the LoRA parallelism along the sequence dimension. $B_t$ is the token block size, and $Q_i$ is the token count of the $i$-th active expert.}
\label{tab:task-decomposition}
\small
\setlength{\tabcolsep}{2pt}
\begin{tabularx}{\columnwidth}{@{}l>{\raggedright\arraybackslash}X>{\raggedright\arraybackslash}Xr@{}}
\toprule
\textbf{Direction} & \textbf{Phase} & \textbf{Dimension} & \textbf{Task Count} \\
\midrule
\multirow{6}{*}{Forward}
& Input gathering        & token               & $Q$ \\
& Input quantization      & expert              & $|\mathcal{A}|$ \\
& Gate+Up GEMM        & expert$\times$tile  & $|\mathcal{A}| \!\times\! P \!\times\! 2$ \\
& Gate+Up LoRA        & expert$\times$token & $|\mathcal{A}| \!\times\! N_t \!\times\! 2$  \\
& Down GEMM           & expert$\times$tile  & $|\mathcal{A}| \!\times\! P$ \\
& Output merging        & token               & $Q$ \\
\midrule
\multirow{7}{*}{Backward}
& Gradient scattering        & token               & $Q$ \\
& Intermediate gradient   & expert$\times$tile  & $|\mathcal{A}| \!\times\! P$ \\
& LoRA gradient projection   & expert$\times$token & $\sum_i \lceil Q_i / B_t \rceil$ \\
& Activation backward & expert              & $|\mathcal{A}|$ \\
& Input gradient          & expert$\times$tile  & $|\mathcal{A}| \!\times\! P \!\times\! 2$ \\
& LoRA input gradient     & expert$\times$token & $|\mathcal{A}| \!\times\! N_t \!\times\! 2$ \\
& Gradient accumulate     & token               & $Q$ \\
\bottomrule
\end{tabularx}
\end{table}

Figure~\ref{fig:dynamic-scheduler} \textcircled{\footnotesize{1}} and \textcircled{\footnotesize{2}} show the two decompositions:

\begin{itemize}
\item \textbf{Base-Weight Computation (Splitting Along Weight Dimensions):} KT-FT partitions each expert weight along a matrix dimension (e.g., hidden channels). Each task streams its assigned weight tile once for all tokens routed to that expert. Splitting the work along the sequence dimension would fetch the same weights repeatedly.

\item \textbf{LoRA Computation (Splitting Along the Sequence Dimension):} KT-FT partitions LoRA computation along the token dimension. Each task processes its assigned token range while reusing the expert's compact adapter weights in L2 cache.
\end{itemize}

At dequeue, KT-FT uses each expert's existing routed token count $Q_i$ to set the number of ready tasks a worker claims. For base-weight tiles of the same shape, a hot expert's tile processes more token rows than a cold expert's tile. A worker claims one costly hot-expert tile at a time, leaving that expert's remaining tiles available to other workers. It claims several short cold-expert tasks in one dequeue to amortize dispatch overhead. For LoRA gradient projection, a larger $Q_i$ can produce more tasks of the same token block size $B_t$. Together with explicit backward tasks that avoid per-operation autograd overhead, the scheduler gives KT-FT a $7\times$ speedup over PyTorch(oneDNN) for the backward-pass operator.

\section{LoRA Expert}\label{sec:algorithmic-needs}

\subsection{Motivation: Residual GPU Memory}\label{sec:lora-expert-motivation}

\begin{figure}[t]
    \centering
    \includegraphics[width=\linewidth]{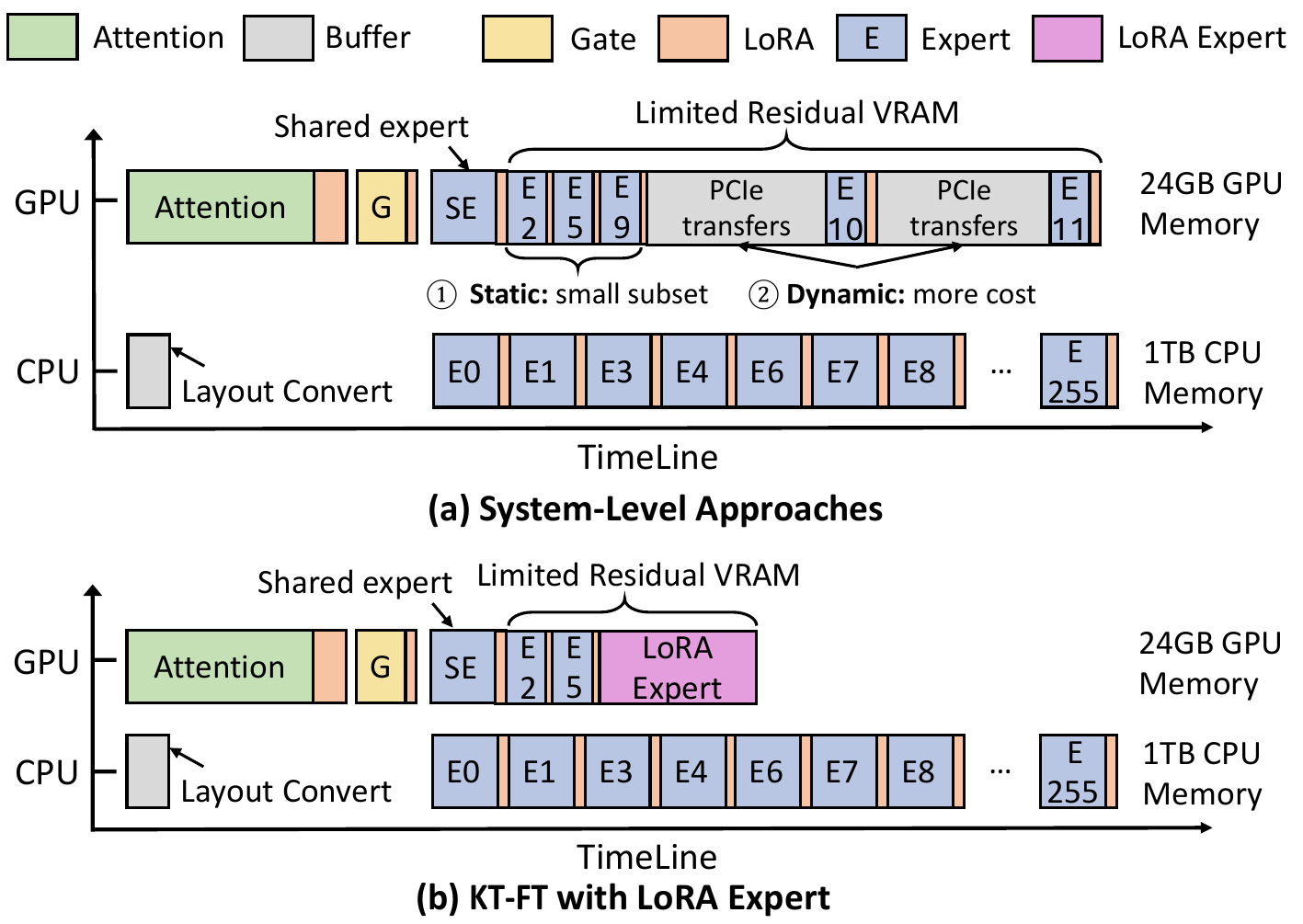}
    \caption{Allocation of residual VRAM. A small subset of hot experts is statically cached, and the remaining capacity is allocated to LE. LE remains on the GPU and runs in parallel with routed experts on the CPU, reducing TTQ.}
    \Description{System-level use of residual GPU memory and the LoRA Expert shared adaptation path.}
    \label{fig:lora-expert}
\end{figure}

The system optimizations in the previous section improve throughput for standard fine-tuning. Because allocating the dense working sets typically does not use all GPU memory, a small fraction remains unallocated (Figure~\ref{fig:lora-expert}a). This residual memory can be used to further accelerate fine-tuning and reduce TTQ, which is the wall-clock time required to reach a target model quality (e.g., validation loss) and is equal to the product of steps-to-quality and time-per-step \cite{10.1145/3352020.3352024,Coleman2017DAWNBenchA,mattson2020mlperftrainingbenchmark}.

Prior system-level approaches use the remaining GPU memory for dynamic expert migration or static expert placement. Both strategies rely on overlapping data movement with computation and predictable expert routing. Even with accurate predictions, PCIe transfers and layout conversion for dynamic expert migration take longer than executing experts on the CPU. Static placement avoids transfer overhead but requires a stable, predictable set of hot experts that fits within the memory budget. Routing demand is difficult to predict, and this budget accommodates only a small subset of routed experts. The best placement we evaluated reduces TTQ by less than 20\%.

KT-FT instead takes an algorithm--system co-design approach. Under domain shift, downstream data induces concentrated, task-dependent routing \cite{wang-etal-2024-expert}. Updates during fine-tuning are therefore concentrated on a small set of hot experts, while many cold experts receive few updates \cite{wei2025hellora}. These observations motivate using limited GPU memory for a shared, routing-independent adaptation path of LoRA Expert (LE) \cite{liu-etal-2026-parameter,dai2024deepseekmoeultimateexpertspecialization}, rather than marginally increasing routed capacity. This path captures common post-training signals for all tokens while preserving the task-specific routing structure established during pre-training. KT-FT runs LE on GPU concurrently with routed experts on CPU, improving adaptation and reducing TTQ without increasing the time per step.

\subsection{Design: Static Shared Adaptation Path}\label{sec:lora-expert-design}

LE provides an optional shared adaptation path for each MoE layer in the CPU--GPU co-computation paradigm. It runs on the GPU in parallel with the routed experts on the CPU and is executed for every token. LE requires no additional routing decision and leaves the original MoE router unchanged. Its down projection is initialized to zero. For an input hidden state $h$, LE computes a shared representation:
\[
h_{\mathrm{LE}} = W_{\mathrm{down}}^{\mathrm{LE}}
\left(\mathrm{SiLU}(W_{\mathrm{gate}}^{\mathrm{LE}} h)
\odot W_{\mathrm{up}}^{\mathrm{LE}} h\right).
\]
The LE output is added to the output of experts:
$h_{\mathrm{out}} = h_{\mathrm{MoE}} + h_{\mathrm{LE}}$. LE weights remain in GPU memory.

Where LE is attached and how it is computed do not depend on the LoRA update rule. It can be enabled independently across LoRA variants without changing their mathematical update rules.

\section{Evaluation}\label{sec:evaluation}

To evaluate KT-FT performance and analyze how its mechanisms contribute to the improvements, we answer the following questions:

\begin{enumerate}[
    label=\textbf{Q\arabic*.},
    leftmargin=2em,
    labelsep=0.5em,
    itemsep=0.35em,
    topsep=0pt,
    parsep=0pt,
    partopsep=0pt
]

\item Can KT-FT's co-computation paradigm improve end-to-end fine-tuning throughput and support longer contexts than existing offloading systems? (\S\ref{sec:end-to-end-performance})

\item How much do the layout engine and thread scheduler each contribute to CPU computation efficiency across fine-tuning stages? (\S\ref{sec:cpu-efficiency})

\item Does allocating residual GPU memory to LE reduce TTQ and improve final model quality? Are the improvements consistent across different LoRA variants?
  (\S\ref{sec:lora-expert-evaluation})

\end{enumerate}

\begin{figure*}[t]
    \centering
    \includegraphics[width=\textwidth]{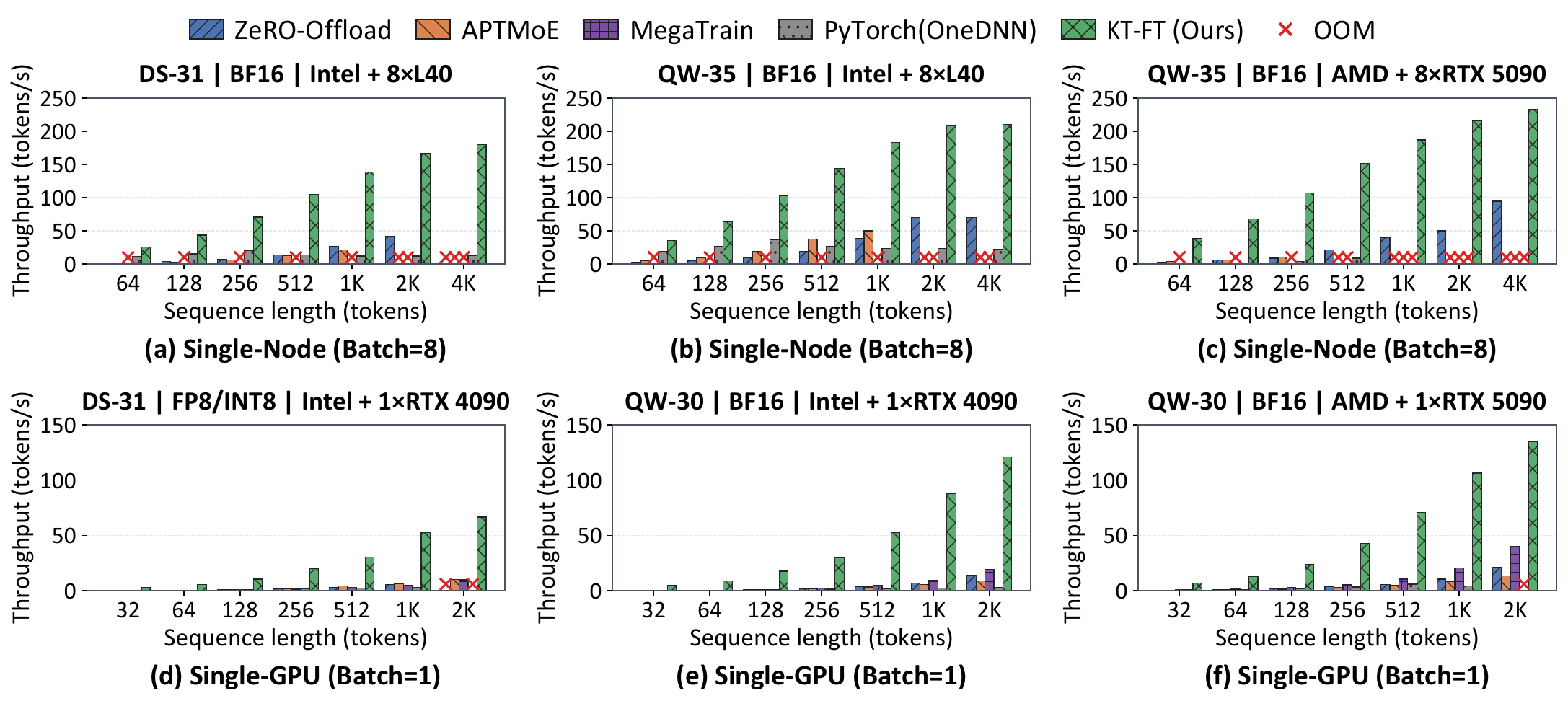}
    \caption{Fine-tuning throughput in total input tokens per second versus sequence length (tokens per sequence).}
    \Description{Six panels compare fine-tuning throughput across sequence lengths and Intel and AMD platforms.}
    \label{fig:end-to-end-throughput}
\end{figure*}

\subsection{Experimental Setup}\label{sec:experimental-setup}

\begin{table}[t]
    \centering
    \small
    \setlength{\tabcolsep}{2pt}
    \caption{Architectures and parameter distributions of the evaluated MoE models. GPU and CPU allocations show parameter placement in our experiments.}
    \begin{tabularx}{\columnwidth}{@{}>{\raggedright\arraybackslash}Xccc@{}}
        \toprule
        \textbf{Configuration} & \textbf{DS-31} & \textbf{QW-35} & \textbf{QW-30} \\
        \midrule

        \multicolumn{4}{l}{\textit{\textbf{Model Architecture}}} \\
        MoE Layers & 58 & 60 & 94 \\
        Routed Experts & 256 & 512 & 128 \\
        Routing Strategy & Top-8 & Top-10 & Top-8 \\
        \midrule

        \multicolumn{4}{l}{\textit{\textbf{Parameter Distribution}}} \\
        Total Parameters & 671B & 397B & 235B \\
        LoRA Parameters ($r=8$) & 3.4B ($\sim$0.5\%) & 3.8B ($\sim$1\%) & 1.7B ($\sim$0.7\%) \\
        Active Parameters & 37B ($\sim$5\%) & 17B ($\sim$4\%) & 22B ($\sim$9\%) \\
        \midrule

        \multicolumn{4}{l}{\textit{\textbf{Deployment Allocation}}} \\
        GPU Parameters & 17B & 10B & 8B \\
        CPU Parameters & 654B & 387B & 227B \\
        \bottomrule
    \end{tabularx}
    \label{tab:model-specs}
\end{table}

\noindent \textbf{Hardware.} We use an Intel platform with two Xeon Gold 6454S CPUs supporting AMX and an AMD platform with two EPYC 9355 CPUs supporting AVX-512 to cover different CPU instruction sets.
We evaluate KT-FT across two generations of CPU--GPU interconnects, using PCIe 4.0 on Intel and PCIe 5.0 on AMD.
For multi-GPU execution, the Single-Node setups use 8$\times$ L40 GPUs and 2~TB of host memory on Intel, and 8$\times$ RTX 5090 GPUs and 1.5~TB of host memory on AMD, covering different GPU classes.
The Single-GPU setups each have 1~TB of host memory and use 1$\times$ RTX 4090 GPU on Intel and 1$\times$ RTX 5090 GPU on AMD.

\noindent \textbf{Baselines.} We compare KT-FT with two classes of end-to-end fine-tuning baselines to evaluate its architectural and system-level design choices. To achieve longer context, KT-FT and all baselines use gradient checkpoint\cite{chen2016sublinear}.

\noindent\textbullet\enspace
\textbf{Offloading Systems:} We use ZeRO-Offload \cite{ren_zero-offload_2021,rajbhandari_zero-infinity_2021}, APTMoE \cite{noauthor_aptmoe_nodate}, and MegaTrain \cite{yuan2026megatrainprecisiontraining100b} as the baselines of GPU-centric offloading paradigm.
For each evaluated setting, we enable their key optimizations and tune their parameters, using the best-performing configurations.
Specifically, we tune bucket sizes, execution overlap, and staging buffers for ZeRO-Offload, and hot-expert selection, prefetch windows, and dispatch granularity for APTMoE.
MegaTrain's Single-GPU configurations use double-buffered GPU layer templates.

\noindent\textbullet\enspace
\textbf{PyTorch(oneDNN):} We use a PyTorch \cite{10.5555/3454287.3455008} implementation of the same CPU--GPU co-computation paradigm as KT-FT, with attention on the GPU and expert computation on the CPU.
We use this baseline to isolate the gains from KT-FT's system optimizations from those due to hardware instruction set acceleration.
For CPU-side expert computation, it builds on oneDNN~\cite{oneDNN2016} as an optimized CPU backend and uses PyTorch autograd for automatic differentiation.
Like KT-FT, it uses AMX on Intel and AVX-512 on AMD.

\noindent \textbf{Models.} We evaluate KT-FT on three frontier MoE models: DeepSeek-V3.1-671B \cite{deepseek_v3_2024} (DS-31), Qwen3.5-397B \cite{qwen3.5} (QW-35), and Qwen3-235B-2507 \cite{qwen3_2025} (QW-30), as detailed in Table~\ref{tab:model-specs}.
For the throughput comparisons with the baselines, we evaluate DS-31 and QW-35 in full precision (BF16) on the Single-Node setup and DS-31 in Int8/FP8 quantization on the Single-GPU setup.
For Single-GPU setup, although KT-FT can run QW-35(BF16), all offloading baselines cause OOM error.
We therefore use QW-30(BF16) for the Single-GPU throughput comparisons on both platforms.

\noindent \textbf{Datasets.} To evaluate LoRA fine-tuning efficiency and downstream task performance, we use CoSER \cite{pmlr-v267-wang25dk} and BeyondDialogue \cite{yu-etal-2025-beyond} for personalized dialogue generation and Llemr \cite{wu2024instruction} for adaptation to specialized domains.
Math and code datasets are excluded because the frontier models have already overfit to those domains, which could obscure differences in fine-tuning efficiency.

\noindent \textbf{LoRA Configurations.} Following LoRA fine-tuning practices \cite{schulman2025lora}, we apply low-rank adaptation to all linear modules with rank $r=8$, scaling factor $\alpha=16$, and a dropout probability of 0.1. We use a learning rate of $10^{-4}$ with a cosine scheduler and a 10\% warm-up ratio.

\begin{figure}[t]
    \centering
    \includegraphics[width=\linewidth]{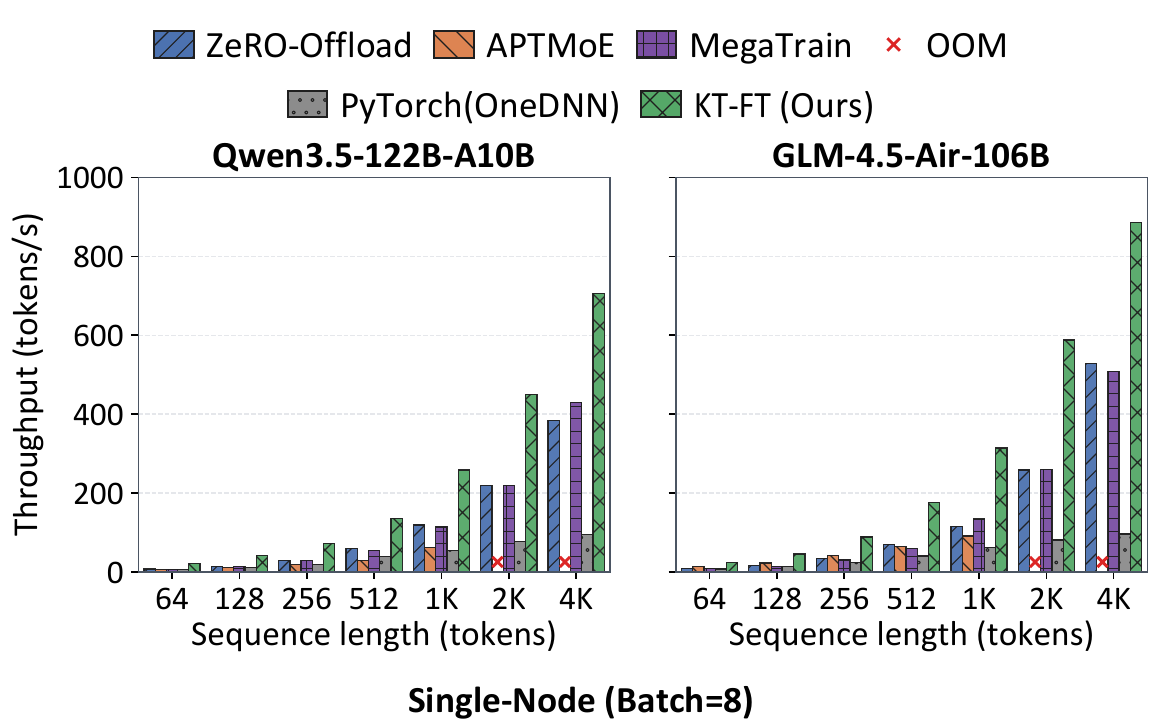}
    \caption{Full-parameter fine-tuning on Single-Node.}
    \Description{Full-parameter fine-tuning throughput for Qwen3.5-122B-A10B and GLM-4.5-Air-106B.}
    \label{fig:full-finetuning-throughput}
\end{figure}

\subsection{End-to-end Performance}\label{sec:end-to-end-performance}

To evaluate how KT-FT addresses the limitations of existing offloading systems, we compare end-to-end throughput (tokens/s) and memory efficiency across sequence lengths.

\noindent \textbf{Throughput Comparison across Paradigms.} KT-FT achieves 5.3$\times$--21.2$\times$ the throughput of the offloading baselines for sequences shorter than 512 tokens, as shown in Figure~\ref{fig:end-to-end-throughput}.
As longer sequences require more computation per transferred weight, KT-FT's relative throughput gain diminishes, but its end-to-end throughput is still about $2.5\times$ that of the fastest offloading baseline with 4K contexts on the AMD single-node setup.
The offloading baselines' memory capacity limits the sequence lengths we can compare.

\noindent \textbf{Scalability and OOM Avoidance.} The bottleneck for offloading systems shifts from PCIe bandwidth to memory capacity as sequence length increases.
The offloading baselines use large pipeline buffers to overlap computation and communication.
These buffers increase memory consumption and cause the baselines to run out of memory with longer contexts.
KT-FT avoids these buffers and fragmented allocations, completing LoRA fine-tuning with 16K contexts.
On a 8-GPU node, KT-FT uses only 10~GB per GPU for BF16 LoRA fine-tuning of DS-31 with a 2K context.

\noindent \textbf{Full-Parameter Fine-Tuning.} We focus on LoRA because it reduces memory requirement of gradients and optimizer states~\cite{hu_lora_2021}, allowing community and production users to explore trillion-parameter frontier models.
Although KT-FT includes LoRA-specific optimizations, its CPU--GPU co-computation paradigm and system optimizations also improve the efficiency of full-parameter fine-tuning.
We evaluate full-parameter fine-tuning of 100B-class models on the Single-Node setup because it has the largest host memory capacity among our experimental platforms.
Theoretically, matrix operations require about 1.5$\times$ as many FLOPs in full-parameter fine-tuning as in LoRA.
The same PCIe transfer bound also applies to full-parameter fine-tuning.
Layout engine still reduces layout conversion overhead, and thread scheduler balances expert work across CPU threads under routing skew.
As shown in Figure~\ref{fig:full-finetuning-throughput}, KT-FT therefore retains a throughput advantage, achieving at least 1.64$\times$ the throughput of the offloading baselines.

\subsection{Ablation Study of System Optimizations}\label{sec:cpu-efficiency}

\begin{figure}[t]
    \centering
    \includegraphics[width=\linewidth]{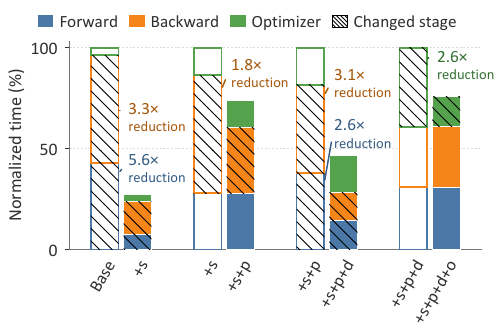}
    \caption{Measured stage times for DS-31 LoRA fine-tuning with a 2K context. Each pair shows the previous (unfilled) and current (filled) configurations, normalized to the previous configuration's total step time. Labels give the speedups for the affected stages. Base is PyTorch(oneDNN), and the final configuration is KT-FT (Ours).}
    \Description{Normalized forward, backward, and optimizer time in successive DS-31 ablation configurations.}
    \label{fig:cpu-efficiency-breakdown}
\end{figure}

Simply shifting expert execution onto the CPU using existing fine-tuning stacks is insufficient for CPU--GPU co-computation.
For example, at a sequence length of 2K in Figure~\ref{fig:end-to-end-throughput}(a), PyTorch(oneDNN) reaches an end-to-end throughput of 12.1 tokens/s, below the 41.6 tokens/s achieved by offloading baselines, whereas KT-FT reaches 166.8 tokens/s after the system optimizations. To quantify each optimization component, we add it successively to PyTorch(oneDNN) shown in Figure~\ref{fig:cpu-efficiency-breakdown}.

The memory pool (+s) improves spatial locality and reduces the instruction overhead of loading weights for each expert GEMM, allowing CPU kernels to use AMX/AVX more efficiently.
These savings apply to both passes, yielding a 5.6$\times$ forward speedup and 3.3$\times$ backward speedup.

The proactive layout pipeline (+p) then overlaps backward weight repacking with GPU attention computation, speeding up the backward stage by an additional 1.8$\times$. Its transposed buffer uses less than 2\% of DS-31's weight storage. Our measurements show that CPU layout conversion takes less time than the GPU attention backward pass even for a 14-token sequence.

\begin{table*}[t]
\centering
\small
\setlength{\tabcolsep}{5pt}
\begin{tabular}{l c cccccc c cccccc}
\toprule
\multirow{2}{*}{\textbf{Workloads}}
& \multicolumn{7}{c}{\textbf{BeyondDialogue (Personalized Chat)}}
& \multicolumn{7}{c}{\textbf{Llemr (Domain-Specific Adaptation)}} \\
\cmidrule(lr){2-8} \cmidrule(lr){9-15}
& B-1 $\uparrow$ & B-2 $\uparrow$ & B-3 $\uparrow$ & B-4 $\uparrow$ & R-1 $\uparrow$ & R-L $\uparrow$ & D-1 $\uparrow$
& B-1 $\uparrow$ & B-2 $\uparrow$ & B-3 $\uparrow$ & B-4 $\uparrow$ & R-1 $\uparrow$ & R-L $\uparrow$ & D-1 $\uparrow$ \\
\midrule
QW-35 Base
  & 0.424 & 0.290 & 0.208 & 0.156 & 0.467 & 0.258 & 0.018
  & 0.083 & 0.038 & 0.021 & 0.013 & 0.119 & 0.094 & 0.124 \\
  QW-35 (Routed)
  & 0.377 & 0.283 & 0.225 & 0.183 & 0.380 & 0.263 & 0.019
  & 0.281 & 0.199 & 0.152 & 0.118 & 0.529 & 0.520 & 0.104 \\
  QW-35 (Shared)
  & 0.393 & 0.305 & 0.247 & 0.205 & 0.462 & 0.315 & \textbf{0.023}
  & 0.384 & 0.280 & 0.219 & 0.175 & 0.552 & 0.538 & 0.164 \\
  QW-35 (KT-FT)
  & \textbf{0.530} & \textbf{0.413} & \textbf{0.336} & \textbf{0.280} & \textbf{0.538} &
  \textbf{0.368} & 0.019
  & \textbf{0.425} & \textbf{0.319} & \textbf{0.256} & \textbf{0.208} & \textbf{0.581} &
  \textbf{0.565} & \textbf{0.205} \\
  \midrule
  DS-31 Base
  & 0.184 & 0.136 & 0.106 & 0.086 & 0.303 & 0.209 & 0.017
  & 0.113 & 0.060 & 0.037 & 0.023 & 0.179 & 0.159 & 0.176 \\
  DS-31 (Routed)
  & 0.493 & 0.388 & 0.318 & 0.268 & 0.531 & \textbf{0.370} & 0.019
  & 0.345 & 0.247 & 0.189 & 0.147 & \textbf{0.582} & \textbf{0.572} & 0.160 \\
  DS-31 (Shared)
  & 0.467 & 0.365 & 0.298 & 0.250 & 0.505 & 0.350 & 0.019
  & 0.376 & 0.271 & 0.207 & 0.162 & 0.572 & 0.561 & 0.164 \\
  DS-31 (KT-FT)
  & \textbf{0.529} & \textbf{0.413} & \textbf{0.337} & \textbf{0.282} & \textbf{0.532} & 0.363 &
  \textbf{0.020}
  & \textbf{0.398} & \textbf{0.290} & \textbf{0.223} & \textbf{0.175} & 0.516 & 0.507 &
  \textbf{0.241} \\
\bottomrule
\end{tabular}
\caption{End-to-end fine-tuning quality on BeyondDialogue and Llemr.}
\label{tab:results}
\end{table*}

\begin{table}[t]
\centering
\renewcommand{\arraystretch}{1.2}
\resizebox{\columnwidth}{!}{%
\begin{tabular}{lccc}
\toprule
\textbf{System Resource} & \textbf{KT-FT} & \textbf{Routed}
& \textbf{Shared} \\
\midrule
Attention Rank (GPU) & 8 & 8 & 8 \\ %
Shared Expert Rank (GPU) & 8 & 8 & 418 \\
Routed Experts Rank (CPU) & 8 & 9 & 8 \\ %
LoRA Expert Rank (GPU) & 512 & N/A & N/A \\ %
\midrule
total trainable parameter & 4.2B & 4.2B & 4.2B \\ %
Hot Experts in GPU Memory & 9 & 10 & 9 \\ %
\bottomrule
\end{tabular}%
}
\caption{Resource allocation for Standard LoRA on QW-35. KT-FT denotes the configuration with LE enabled.} %
\label{tab:iso-parameter-config}
\end{table}

Adding dynamic scheduling and explicit backward tasks (+d) yields further speedups of 2.6$\times$ for the forward pass and 3.1$\times$ for the backward pass.
The backward pass benefits more because it incurs additional overhead for autograd graph traversal, dependency tracking, and synchronization during gradient accumulation.
For experts receiving few routed tokens and for low-rank LoRA projections, each gradient operation performs little computation, so these overheads account for a large fraction of its execution time.
KT-FT replaces per-operation autograd execution with backward tasks that it schedules across experts, reducing framework overhead and keeping CPU threads busy despite uneven expert loads.
To compare with more advanced baselines, we compare the scheduler with KTransformers under the same experimental setup. Because the KTransformers dynamic scheduler targets forward-only inference, we extend it with the same backward-task decomposition as KT-FT. KT-FT achieves a $2.4\times$ speedup over the extended KTransformers scheduler.

The previous optimizations reduce expert computation time, but optimizer time remains unchanged and now accounts for 39.1\% of the step time.
Although LoRA updates only a small fraction of model parameters, processing many small matrices separately incurs substantial memory access and per-operation overhead.
The contiguous layout (+o) enables the optimizer to access memory sequentially and amortize per-operation overhead through batched updates, yielding 2.6$\times$ speedup for the optimizer stage.

\begin{figure}[t]
\centering
\includegraphics[width=\linewidth]{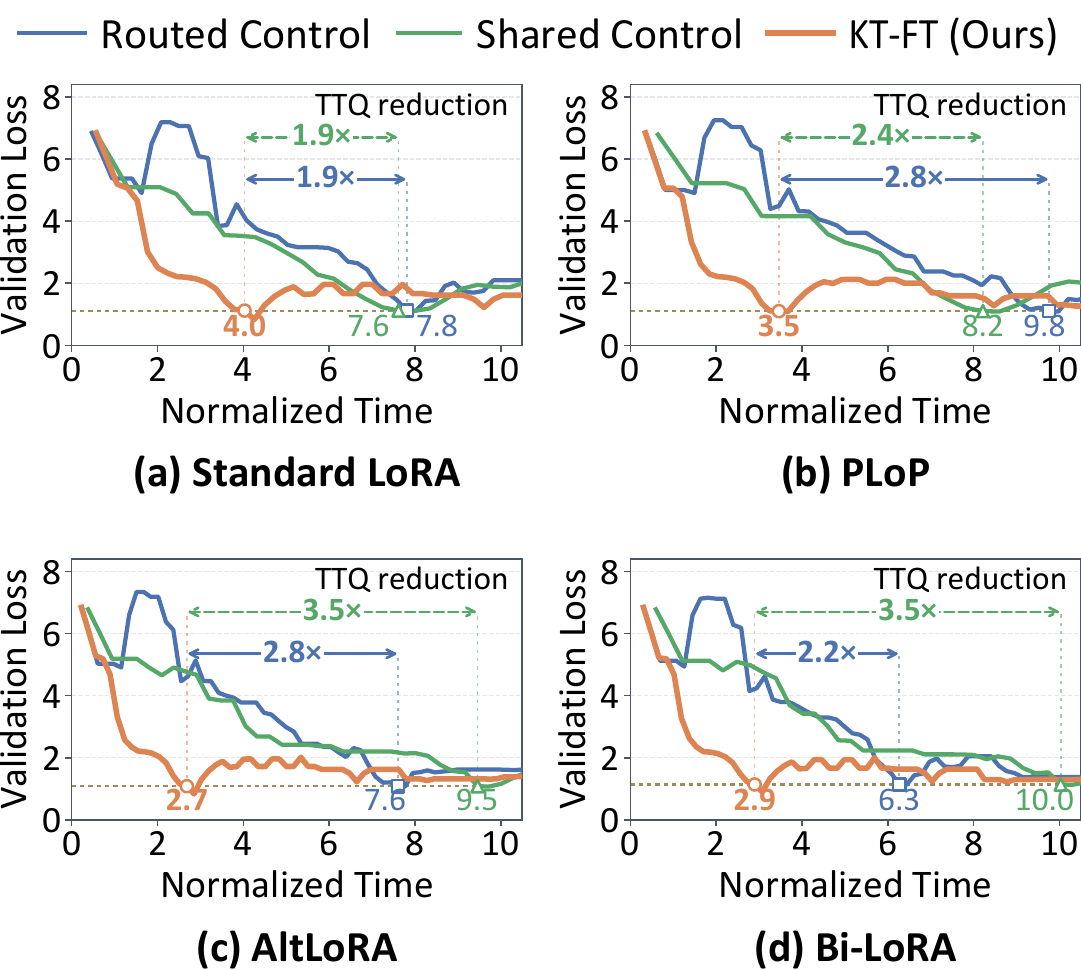}
\caption{Loss convergence of KT-FT (Ours) and the two controls across LoRA variants.}
\Description{Four loss-convergence panels compare KT-FT with routed and shared controls.}
\label{fig:lora-expert-convergence}
\end{figure}

\subsection{LoRA Expert}\label{sec:lora-expert-evaluation}

In this section, we answer whether allocating residual GPU memory to LE reduces TTQ and improves final model quality. To evaluate improvements across LoRA variants, we choose three broad classes of modifications to standard LoRA: target module selection (PLoP~\cite{hayou_plop_2026}), auxiliary training branches (Bi-LoRA~\cite{liu_bilora_2026}), and optimizer update rules (AltLoRA~\cite{yu_altlora_2025}).

For all LoRA algorithms, we use the same two control designs to show that simply increasing the LoRA rank in either existing adaptation path cannot achieve the same TTQ reduction as LE. The Routed Control increases the rank of the existing routed adapters to match the total trainable parameters. The Shared Control increases the rank of the existing shared adaptation to match the active adaptation parameters per token. As an example, Table~\ref{tab:iso-parameter-config} lists the QW-35 resource allocation for Standard LoRA with LE and the two controls.

\noindent \textbf{Time-to-Quality.} Following DAWNBench \cite{10.1145/3352020.3352024,Coleman2017DAWNBenchA} and MLPerf Training \cite{mattson2020mlperftrainingbenchmark}, TTQ is defined as the wall-clock time required to reach a comparable quality target and reflects the convergence efficiency. For each LoRA method, we set the quality target to 5\% above the fully converged validation loss.

Figure~\ref{fig:lora-expert-convergence} shows that KT-FT with LE reduces TTQ by a factor of at least $1.9$ relative to both the Routed Control and the Shared Control across different LoRA algorithms, showing that LE can be combined with these distinct update rules.

In the same fine-tuning runs, LE accounts for 19.3--20.6\% of the measured MoE gradient norm across the four LoRA methods, whereas routed experts account for 99.0--100\% in the two controls. The existing shared expert accounts for less than 1\% even when its LoRA rank is increased in the Shared Control. Thus, despite a cold expert's limited updates \cite{wei2025hellora}, a token routed to that expert also receives adaptation from LE, whose training includes tokens routed to other experts.

\noindent \textbf{Model Quality.} We evaluate final model quality on BeyondDialogue and Llemr using QW-35 and DS-31. We report precision with BLEU-$n$ (B-$n$) \cite{papineni-etal-2002-bleu}, recall with ROUGE-$n$ (R-$n$) \cite{lin-2004-rouge}, distinctness with Distinct-$n$ (D-$n$) \cite{li-etal-2016-diversity}, and sequence coherence with ROUGE-L (R-L). As shown in Table~\ref{tab:results}, at full convergence, models fine-tuned with LE outperform the base models and the two controls on most metrics across both models and workloads.

\section{Real-World Deployment Experiences}\label{sec:deployments}
KT-FT has been adopted by enterprises adapting models for downstream applications, enterprise foundation model training teams, and laboratory researchers.
This section reports experiences in local deployments with limited GPU resources.

\noindent \textbf{Downstream Adaptation for Enterprises.} Small and medium-sized enterprises often require local execution to maintain data privacy when adapting MoE models for proprietary tasks, such as document QA and vertical assistants.
However, limited GPU resources constrain local deployments.
In one deployment case, the technical team at Hisense Group migrated its local fine-tuning workflow from LlamaFactory (with its standard DeepSpeed backend) on 16 A100 GPUs to LlamaFactory with KT-FT on 8 RTX~4090 GPUs.
Compared with the original deployment on 16 A100 GPUs, KT-FT reduced the average end-to-end completion time from 22.4 to 14.3 hours, providing a 1.6$\times$ speedup, while lowering the direct compute cost per iteration by 81.5\%.
Moreover, across repeated adaptation tasks, KT-FT reuses expert weights, achieving efficient multi-LoRA fine-tuning and inference.

\noindent \textbf{Foundation Model Research and Development.} The Joy AI team used KT-FT for LoRA fine-tuning to explore and test new ideas.
On RTX 4090 GPUs, the team fine-tuned its 700B-parameter MoE with 65K contexts, achieving a 5\% gain in performance.
KT-FT allowed the team to validate new algorithms on these consumer GPUs and iterate quickly.
The team also used KT-FT to generate rollouts for agentic post-training and validate complex rollout workflows.
KT-FT served as a backend for the team's own frameworks, which were similar to verl \cite{verl}.

\noindent \textbf{Model Experiments for Laboratory.} Several laboratory teams used KT-FT for local experiments with limited resources.
In a study of adaptive memory in emotional conversation, one team fine-tuned Qwen3.5-397B on RTX 4090 using KT-FT.
The study used 37,313 training samples and 4,145 test samples.
Another team studied the generation of diverse advertisements from e-commerce product reviews, using a benchmark containing 88,608 reviews of 500 products.
They used KT-FT to generate advertisements with models including Kimi-K2-Thinking, MiniMax-M2.5, and Qwen3-235B-A22B.

\section{Related Work}\label{sec:related-work}

\noindent \textbf{Offloading and Expert Management.}
Offloading systems reduce GPU memory use by storing training state in CPU memory \cite{fang_patrickstar_2023}.
They improve training efficiency by coordinating data transfers \cite{liao_ratel_2025} and overlapping transfers with computation \cite{feng_mobius_2023,yang_efficient_2026}.
For distributed MoE training, expert placement \cite{hu_communication-efficient_nodate,nie_flexmoe_2023}, prefetching \cite{zhang_popfetcher_2025}, and token compression \cite{nie_lsh-moe_2024} reduce communication overhead.
Buffer reuse \cite{zhang_mpipemoe_2023} and activation recomputation \cite{zhao_memfine_2026} also reduce memory use.
KT-FT reduces CPU--GPU weight transfers during the forward and backward passes by executing experts on the CPU and exchanging activations and their gradients.

\noindent \textbf{CPU--GPU Co-computation.}
Inference systems reduce expert loading overhead through caching and prefetching \cite{yu_taming_2025} and use CPUs for model computation \cite{na_flexinfer_nodate,chen_16_2025,zhu_dali_2026}.
Adapter serving improves GPU utilization through request batching \cite{chen_punica_2023,sheng_s-lora_2024} and balances load through request migration \cite{wu_dlora_2024}.
During prefill, CPU execution of adapters can also overlap adapter loading \cite{li_toppings_nodate}.
Training systems also use CPUs for parameter updates \cite{lan_zenflow_2025,lian_superoffload_2025} and for lightly loaded experts in APTMoE's pipeline~\cite{noauthor_aptmoe_nodate}.
KT-FT supports MoE fine-tuning through CPU--GPU co-computation, combining layout optimization, expert scheduling, and batched parameter updates.

\noindent \textbf{Parameter-Efficient Fine-Tuning.}
Low-rank updates reduce the number of trainable parameters while keeping base model weights frozen \cite{hu_lora_2021,dettmers2023qloraefficientfinetuningquantized,zhang_adaptive_2022}.
Related methods route among adaptation experts \cite{li_mixlora_2024,zhang_milora_2024,liao_hmora_2024} or reuse low-rank components across experts \cite{zhao_mosld_2025,zeng_smore_2025}.
The system-algorithm co-design in KT-FT, named LoRA Expert, couples shared adaptation with CPU--GPU co-computation, using residual GPU memory for a routing-independent branch that processes every token in parallel with routed CPU experts to reduce TTQ.

\section{Conclusion}\label{sec:conclusion}

We presented KT-FT, a system for local LoRA fine-tuning of trillion-parameter MoE models on CPU--GPU platforms.
Executing experts on CPUs avoids PCIe weight transfers, while layout and scheduling optimizations improve the CPU utilization.
KT-FT achieves 2.5$\times$--21.2$\times$ throughput of offloading baselines with standard LoRA.
KT-FT also accelerates full-parameter fine-tuning of 100B-class MoE models.
Users can adapt MoE models with limited GPU resources while keeping data on private infrastructure and reducing costs.

\begin{acks}
We thank all developers who contributed to fine-tuning support in the KTransformers community. We especially thank Hao Wang of Joy AI and Chenhui Xiong of Hisense Group for helping test KT-FT's LoRA fine-tuning, full-parameter fine-tuning, and reinforcement learning functionality, and for providing the real-world deployment data reported in this paper.
\end{acks}

\begingroup
\setlength{\emergencystretch}{1em}
\bibliographystyle{acm-reference-format}
\bibliography{references}
\endgroup

\end{document}